\documentclass[conference]{IEEEtran}
\IEEEoverridecommandlockouts

\usepackage{cite}
\usepackage{amsmath,amssymb,amsfonts}
\usepackage{algorithmic}
\usepackage{graphicx}
\usepackage{textcomp}
\usepackage{xcolor}

\usepackage{booktabs}
\usepackage{tabularx}
\usepackage{makecell}
\usepackage[hidelinks]{hyperref}

\def\BibTeX{{\rm B\kern-.05em{\sc i\kern-.025em b}\kern-.08em
    T\kern-.1667em\lower.7ex\hbox{E}\kern-.125emX}}

\begin{document}

\title{Two-Stage Adaptive QUBO Optimization for Preference-Aware Stock Selection and Portfolio Allocation
\thanks{This work was supported by the National Science
and Technology Council (NSTC), Taiwan, under Grant
NSTC 114-2112-M-033-010-MY3 (Applications of Quantum
Computing in Financial Market Simulation and Optimization)
and Grant NSTC 114-2119-M-033-001.}
}

\author{
\IEEEauthorblockN{Po-Hung Liu }
\IEEEauthorblockA{
Master Program in Intelligent Computing and Big Data\\
Chung Yuan Christian University, Taiwan\\
Email: paulphliu@gmail.com
}
\and
\IEEEauthorblockN{Yen-Jui Chang}
\IEEEauthorblockA{
Master Program in Intelligent Computing and Big Data\\
Quantum Information Center\\
Chung Yuan Christian University, Taiwan\\
Email: aceest@gmail.com
}
}

\maketitle

\begin{abstract}
This study develops a two-stage adaptive Quadratic Unconstrained
Binary Optimization (QUBO) framework that integrates
preference-aware stock selection with market-informed portfolio
allocation using classical simulated annealing. A common QUBO
energy model adapts its allocation objectives through predefined
parameter policies.

Experiments over 24 quarters compare four fully fixed policies
with a fully adaptive policy. A factorial analysis examines
the conditional effects of the risk coefficient $\beta$ and
stock-exposure target $\rho$. Adaptive $\beta$ policies reduce
estimated portfolio variance by 29.2--31.4\%, while adaptive
$\rho$ policies achieve the specified 85\% defensive exposure
target without post-optimization adjustment.

The fully adaptive policy achieves cumulative returns of
384.95\% for Growth and 231.22\% for Income, exceeding their
fully fixed alternatives and matched Taiwan 50 ETF (0050)
benchmarks. For Balanced, a fixed policy achieves a higher
cumulative return. Income maintains the highest mean quarterly
dividend contribution across all five primary policies.

These retrospective results demonstrate the flexibility of
QUBO energy modeling rather than universal performance
superiority. By separating market-state prediction from
allocation optimization, the framework supports different
allocation objectives without relying on a single fixed
parameter setting.
\end{abstract}



\section{Introduction}

Portfolio construction involves two major decisions:
which stocks to select and how to allocate capital.
Investors may have different preferences for earnings
growth and dividend income, while changing market
conditions may require different levels of risk and
stock exposure
\cite{markowitz1952,grahamKumar2006}.

Quadratic Unconstrained Binary Optimization (QUBO)
provides a common energy-based framework for discrete
optimization through reward and penalty terms
\cite{glover2019qubo}.
However, a fixed QUBO parameter setting may not be
suitable for all market conditions.
Rather than searching for a universally effective
parameter setting, this study investigates how a
common QUBO energy model can adapt its optimization
objectives to different investment needs and market
conditions.

We develop a two-stage adaptive QUBO framework using
classical simulated annealing (SA).
Stage I selects stocks according to Growth, Balanced,
and Income preferences.
Stage II performs quarterly portfolio allocation using
market-informed parameter policies.
Dual-Wave serves as an interface between market-state
information and QUBO parameter selection.

The main contributions are:

\begin{enumerate}

    \item \textbf{Two-Stage Preference-Aware Optimization:}
    Integrating stock selection and portfolio allocation,
    with return attribution to examine the economic
    effects of investor preferences.

    \item \textbf{Regime-Adaptive Energy Policies:}
    Adjusting risk penalties, stock exposure, and
    weight encoding within a common QUBO model
    according to market-state information.

    \item \textbf{Controlled Parameter Evaluation:}
    Examining allocation flexibility and risk--return
    trade-offs through fixed versus adaptive policies,
    factorial analysis, and the Taiwan 50 ETF (0050)
    benchmark.

\end{enumerate}

Experiments over 24 quarters examine how investor preferences
influence portfolio outcomes and how adaptive parameter
policies control estimated risk, concentration, and stock
exposure. The objective is not to identify a universally
optimal parameter setting, but to demonstrate how a common
QUBO energy model can represent different allocation objectives.

The framework separates market-state prediction from
allocation optimization, allowing improvements in market
information and solution methods without changing the
underlying model. Its binary quadratic representation also
provides a basis for future quantum and hybrid optimization
studies.


\section{Related Work}

Modern portfolio theory provides a foundation for
balancing expected return and investment risk
\cite{markowitz1952}.
Factor-based studies support the use of firm
characteristics in stock selection
\cite{famaFrench1992}, while differences in dividend
preferences highlight the importance of investor-specific
objectives \cite{grahamKumar2006}.
Benchmark comparisons are also important for evaluating
portfolio optimization methods \cite{demiguel2009}.

QUBO and Ising models provide a common framework for
representing discrete optimization problems through
reward and quadratic penalty terms
\cite{lucas2014,glover2019qubo}.
Simulated annealing (SA) provides a classical approach
to solving these problems \cite{kirkpatrick1983};
together with coherent Ising machines, GPU-accelerated
SA has been studied as a quantum-inspired Ising solver
\cite{chang2024ising}.
Quantum and annealing-based methods have also been
surveyed and applied for financial decision-making
\cite{rosenberg2016,orus2019,chang2023prospects}.
Quantum-inspired allocation has also been explored
outside the QUBO setting, e.g., quantum stochastic
walks that yield continuous, diversified weights
\cite{chang2026qsw}; the present framework instead
retains a binary weight encoding so that the same
energy model remains compatible with Ising-type solvers.

Market-regime modeling provides a basis for adapting
investment decisions to changing market conditions
\cite{hamilton1989}.
Building on these research directions, this study
focuses on the adaptability of QUBO energy models.
We integrate preference-aware stock selection with
regime-adaptive portfolio allocation within a
two-stage framework.
Rather than changing the underlying QUBO formulation,
market information is used to select predefined
parameter policies.
Fully fixed versus adaptive comparisons and factorial
analysis are then used to examine the economic outcomes
and allocation control achieved by these policies.

\section{Methodology}

\subsection{Two-Stage Adaptive QUBO Framework}

\begin{figure}[!t]
    \centering
    \includegraphics[width=\columnwidth]{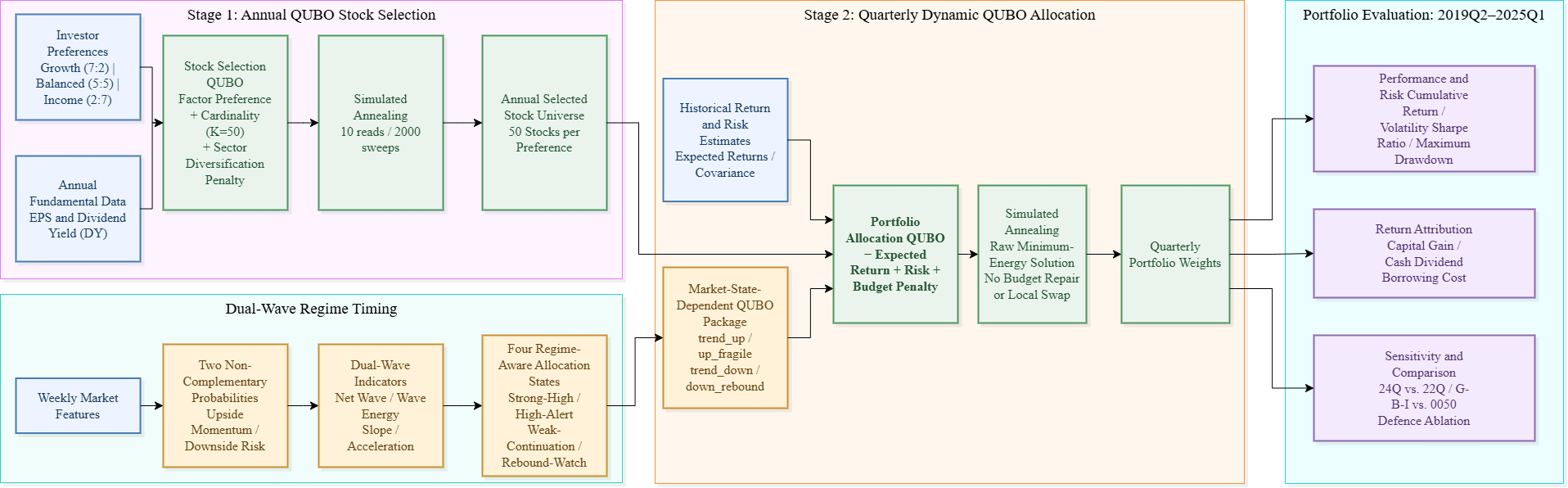}
    \caption{Two-stage adaptive QUBO framework.
    Investor preferences guide stock selection, while
    market-state information guides portfolio parameter
    selection.}
    \label{fig:framework}
\end{figure}

The proposed framework integrates annual stock selection
with quarterly portfolio allocation, as shown in
Fig.~\ref{fig:framework}. Stage I selects 50 stocks
according to investor preferences. Stage II optimizes
portfolio weights using updated financial estimates
and predefined parameter policies.

Market-state information guides parameter selection
without changing the underlying QUBO formulation.
Both stages use classical simulated annealing (SA).

\subsection{Preference-Aware Stock Selection}

Earnings per share (EPS) and dividend yield (DY)
represent three investor preferences: Growth (G1),
Balanced (B1), and Income (I1). Growth denotes an
earnings-oriented preference based on EPS levels
rather than an explicit forecast of earnings growth.
Their EPS:DY weight ratios are 7:2, 5:5, and 2:7,
respectively, normalized to a common weight sum of seven.

For stock $i$, year $y$, and preference $p$, the
selection reward is

\begin{equation}
a_{i,y}^{(p)}
=
w_{\mathrm{EPS}}^{(p)}z_{\mathrm{EPS},i,y}
+
w_{\mathrm{DY}}^{(p)}z_{\mathrm{DY},i,y},
\label{eq:selection_reward}
\end{equation}

where $z_{\mathrm{EPS}}$ and $z_{\mathrm{DY}}$ are
standardized factor values. The common weight scale
controls the reward coefficient magnitude relative
to the structural penalties.

The stock-selection QUBO is formulated as

\begin{equation}
\begin{aligned}
E_y^{(p)}(x)
={}&-\sum_i a_{i,y}^{(p)}x_i
+6\left(\sum_i x_i-50\right)^2\\
&+2\sum_{(i,j)\in S_y}x_i x_j,
\end{aligned}
\label{eq:selection_qubo}
\end{equation}

where $x_i\in\{0,1\}$ indicates stock selection
and $S_y$ contains unordered same-sector stock pairs.
The second term penalizes deviations from 50 selected
stocks, while the third discourages sector concentration.

The preference score represents investment objectives
rather than predicted stock returns. All preferences
share the same structural penalties and use EPS and
DY rewards without additional PE/PB score penalties.

\subsection{Regime-Adaptive Portfolio Allocation}

Each stock weight is represented by four binary
variables:

\begin{equation}
w_i^{(j)}
=
s_j(q)\sum_{b=0}^{3}2^b z_{i,b},
\qquad z_{i,b}\in\{0,1\},
\label{eq:weight_encoding}
\end{equation}

where $s_j(q)$ is the Bit Step of policy $j$ in
quarter $q$. The maximum representable stock weight
is $15s_j(q)$.

All allocation policies share the same QUBO energy
formulation:

\begin{equation}
\begin{aligned}
H_{q,j}(z)
={}&-\alpha\hat{\mu}_q^T w\\
&+\beta_j(q)w^T\hat{\Sigma}_q w\\
&+\gamma_j(q)
\left(\mathbf{1}^T w-\rho_j(q)\right)^2,
\end{aligned}
\label{eq:portfolio_energy}
\end{equation}

where $\hat{\mu}_q$ and $\hat{\Sigma}_q$ are estimated
daily returns and covariance. Expected returns combine
approximately two-year and two-month sample means
with equal weights. Covariance is estimated from the
long window and regularized by $10^{-8}I$.

The return coefficient $\alpha=30$ is fixed.
The coefficient $\beta$ controls the risk penalty,
$\gamma$ controls the exposure-deviation penalty,
and $\rho$ defines the target stock exposure.
The Bit Step $s$ determines weight resolution
and the maximum individual stock weight.

\textit{QUBO matrix representation:}
Let $a=(i,b)$ index a binary variable with coefficient
$c_a=s_j(q)2^b$. For a given quarter and policy,
the upper-triangular QUBO representation is

\begin{equation}
H_{q,j}(z)
=
z^T Q_{q,j}z+\gamma_j\rho_j^2,
\label{eq:qubo_matrix}
\end{equation}

with diagonal coefficients

\begin{equation}
\begin{aligned}
Q_{aa}
={}&-\alpha\hat{\mu}_{i,q}c_a\\
&+\beta_j\hat{\Sigma}_{ii,q}c_a^2\\
&+\gamma_j(c_a^2-2\rho_j c_a),
\end{aligned}
\label{eq:qubo_diagonal}
\end{equation}

and pairwise coefficients for $a<d$,

\begin{equation}
Q_{ad}
=
2c_a c_d
\left(\beta_j\hat{\Sigma}_{ik,q}+\gamma_j\right),
\label{eq:qubo_pairwise}
\end{equation}

where bits $a$ and $d$ belong to stocks $i$ and $k$,
respectively. Quarter indices are omitted from the
policy coefficients for clarity.

The coefficient $\beta$ modifies both diagonal and
pairwise terms. With other parameters fixed, $\rho$
changes only the diagonal coefficients and the
constant offset, while leaving the pairwise
coefficients unchanged. These provide distinct
mechanisms for adapting the allocation objective.

\textit{Market-state identification:}
Dual-Wave uses weekly moving-average, trend,
reversal, and market-breadth features. Two logistic
classifiers estimate the probability of a positive
four-week cumulative return and the probability
of a negative return in either of the next two weeks.

Five-week and two-week rolling averages form slow
and fast probability waves, respectively.
Weighted aggregation of weekly state scores and
transition rules produces four quarterly market
states: Strong-High (SH), High-Alert (HA),
Weak-Continuation (WC), and Rebound-Watch (RW).

SH and RW activate nondefensive policies, while
HA and WC activate defensive policies.
The adaptive parameter mapping is

\begin{equation}
\boldsymbol{\theta}_q
=
\Pi(R_q)
=
(\beta_q,\gamma_q,\rho_q,s_q),
\label{eq:parameter_mapping}
\end{equation}

where $R_q$ is the quarterly market state and
$\Pi$ is a predefined parameter mapping.

This design allows market information to change
the allocation objective and weight grid while
preserving the common QUBO structure.

\subsection{Two-Layer Policy Evaluation}

\textit{Layer 1: Fully fixed versus adaptive policies.}
Four fixed packages (F1--F4) maintain constant
parameters while reoptimizing weights quarterly.
$\mathrm{DD}$ selects parameters according to
the market state.

\begin{table}[!t]
\caption{Fixed packages and regime-adaptive parameter
settings. All policies use $\alpha=30$.
Fixed $\beta_F=0.001$ and $\rho_F=1.00$.}
\label{tab:parameter_settings}
\centering
\footnotesize
\begin{tabular}{ccrrrr}
\hline
Fixed & State & $\gamma$ & $s$ & $\beta_D$ & $\rho_D$ \\
\hline
F1 & SH & 1    & .02 & 100  & 1.00 \\
F2 & HA & 500  & .01 & 500  & .85  \\
F3 & WC & 2500 & .01 & 1000 & .85  \\
F4 & RW & 500  & .02 & 100  & 1.00 \\
\hline
\end{tabular}
\end{table}

As shown in Table~\ref{tab:parameter_settings},
F1 and F4 allow individual stock weights up to 30\%,
while F2 and F3 limit them to 15\%.
All fixed packages target 100\% stock exposure,
whereas $\mathrm{DD}$ targets 85\% under HA and WC.
Exposure targets are implemented as soft penalties.

\textit{Layer 2: Conditional parameter analysis.}
A $2\times2$ factorial design compares fixed (F)
and adaptive (D) settings of $\beta$ and $\rho$:
$\mathrm{FF}$ (both fixed),
$\mathrm{FD}$ (adaptive $\rho$),
$\mathrm{DF}$ (adaptive $\beta$), and
$\mathrm{DD}$ (both adaptive).
All four policies share regime-dependent $\gamma$
and Bit Step; thus, $\mathrm{FF}$ is not fully fixed.

For a matched allocation measure $Y$, the
conditional policy differences are

\begin{equation}
\begin{aligned}
\Delta_{\beta|F}&=Y_{\mathrm{DF}}-Y_{\mathrm{FF}},
&
\Delta_{\beta|D}&=Y_{\mathrm{DD}}-Y_{\mathrm{FD}},\\
\Delta_{\rho|F}&=Y_{\mathrm{FD}}-Y_{\mathrm{FF}},
&
\Delta_{\rho|D}&=Y_{\mathrm{DD}}-Y_{\mathrm{DF}}.
\end{aligned}
\label{eq:conditional_effects}
\end{equation}

The fixed $\beta=0.001$ provides a weak-risk-penalty
reference. These contrasts evaluate the specified
parameter policies, including differences in $\beta$
magnitude and regime-dependent variation, rather
than switching alone. Both experimental layers
use matched financial inputs and share the same
$\mathrm{DD}$ observations.


\section{Experimental Setup}

\subsection{Data and Experimental Design}

Financial data are obtained primarily from FinMind.
The initial research universe contains 1,229
TWSE-classified securities, with 764--847 eligible
candidates per year after data screening.

Annual stock selection covers 2019--2024 using
the previous fiscal year's EPS proxy and the latest
eligible dividend yield within 20 calendar days
before selection.
Quarterly screening leaves 44--50 eligible stocks,
corresponding to 176--200 binary allocation variables.

The evaluation covers 24 quarters
(2019Q2--2025Q1) and three investor preferences,
forming 72 matched preference-quarter groups.
All policies within each group share the same
eligible stocks, entry dates, estimation conventions,
and accounting rules.

Layer 1 contains 360 policy-quarter records,
while Layer 2 contains 288.
Since D\_D is shared, the study includes eight
distinct policies and 576 nonduplicated records.
The 24 quarterly market-state assignments are
common to all preferences.

\subsection{Optimization Settings}

Stage I uses a custom classical SA implementation,
while Stage II uses \texttt{dwave-neal}.
Both stages use 10 reads and 2,000 sweeps per read.
Stage II follows a common quarter-based random
seed convention across policies.

The lowest observed-energy solution is retained
without normalization, greedy replacement, or repair.
Archived solutions are reused where applicable.

\subsection{Evaluation and Benchmark}

Performance is evaluated using cumulative return,
annualized volatility, maximum drawdown (MDD), and
Sharpe ratio with a zero risk-free rate. Allocation
diagnostics include estimated variance, stock-normalized
concentration (HHI), stock exposure, and target attainment.

The dividend-inclusive Taiwan 50 ETF (0050) benchmark
follows the same quarterly compounding and dividend
reinvestment conventions. Preference-matched entry dates
are used for performance comparison, while a common
scheduled-entry series supports return attribution and
downside evaluation.

Returns are decomposed into capital-value changes,
cash dividends, other corporate-action cash, and signed
financing costs. The compounded contribution of component
$k$ is

\begin{equation}
\begin{aligned}
C_k^{\mathrm{pp}}
&=100\sum_{q=1}^{24}W_{q-1}R_{qk},\\
\sum_k C_k^{\mathrm{pp}}
&=100(W_{24}-1),
\end{aligned}
\end{equation}

where $W_{q-1}$ is accumulated quarter-opening wealth,
$W_0=1$, and $R_{qk}$ is the quarterly return contribution
of component $k$.

This study uses controlled retrospective comparisons
to examine energy-model adaptability rather than to
establish out-of-sample investment performance.
Parameter settings were informed by exploratory analysis
within the same historical period. The screened stock
universe, financial information timing, and weekly
forward-label maturity have not undergone a complete
point-in-time audit. Selected corporate-action records
also require further validation. Transaction costs,
taxes, and realistic margin constraints are excluded.

The reported results should therefore be interpreted
as evidence of allocation behavior under the specified
experimental conditions rather than as directly
implementable investment performance.


\section{Results and Discussion}

\subsection{Investor Preferences and Return Composition}

The annual stock selections show consistent
differences across investor preferences.
Over six years, the mean selected EPS values
for G1, B1, and I1 are NT\$23.58, NT\$19.31,
and NT\$13.40, respectively.
The corresponding dividend yields are
6.17\%, 8.01\%, and 9.02\%.
Both orderings hold in all six years.

All 180 archived SA reads attain the 50-stock
target without repair.
The selected stock sets cover an average of
26.0--28.2 sectors across the three preferences.
Mean read-to-read Jaccard similarity ranges
from 0.7294 to 0.8738, with Income showing
the highest selection repeatability.

These results show that the preference-aware
QUBO produces diversified stock sets with
observable consistency across SA reads.

\begin{figure}[t]
    \centering
    \includegraphics[width=\columnwidth]
    {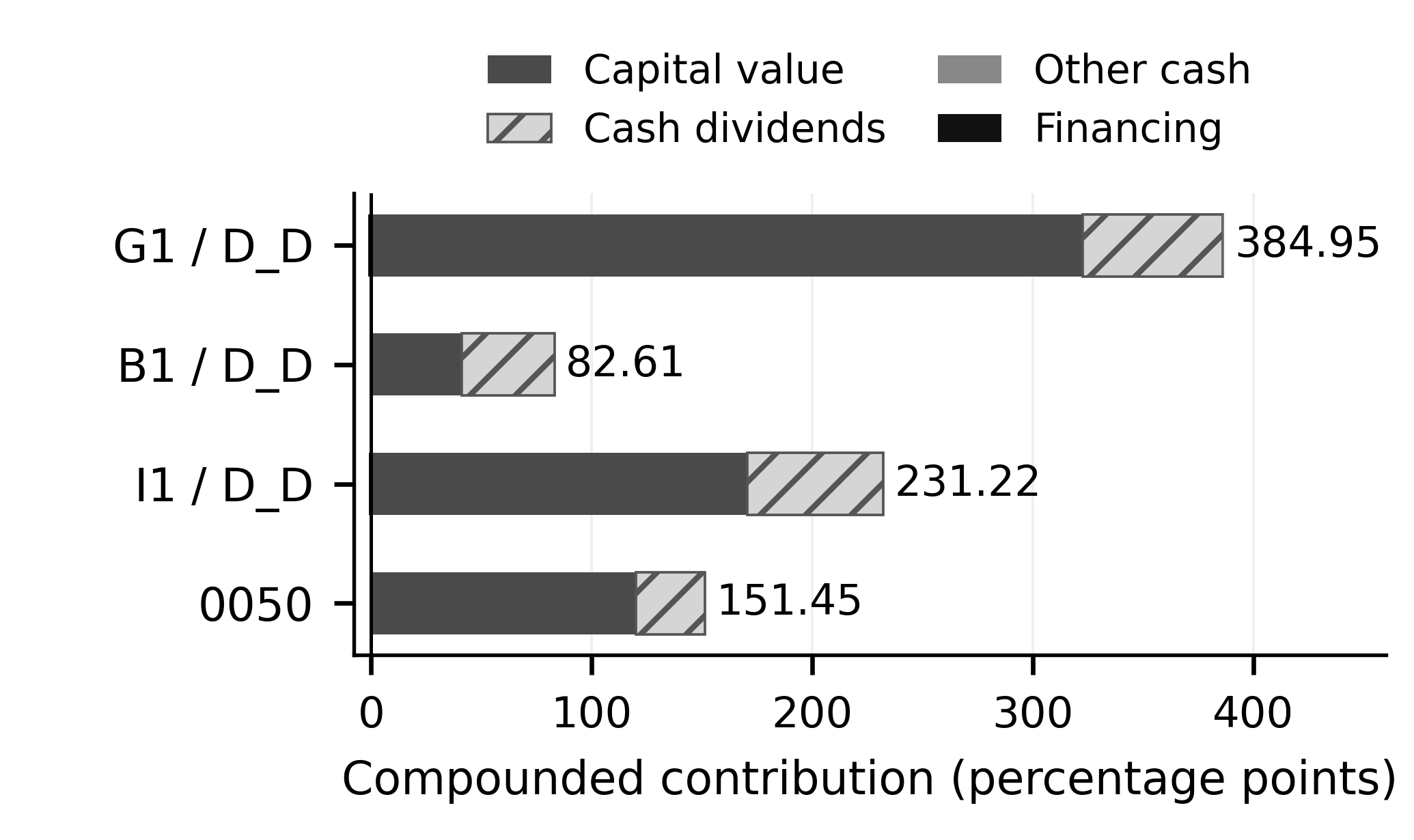}
    \caption{Compounded return attribution under
    D\_D and the common-entry 0050 benchmark.
    Components are expressed in percentage points
    of initial equity. Labels indicate total
    cumulative returns.}
    \label{fig:v_attribution_primary}
\end{figure}

The preference differences also appear in
portfolio returns.
As shown in Fig.~\ref{fig:v_attribution_primary},
capital-value changes are the main source of
Growth returns, while cash dividends contribute
substantially to Income returns.

Income achieves the highest mean quarterly
cash-dividend contribution under each of the
five primary policies.
Under D\_D, the mean quarterly contributions
for G1, B1, and I1 are 1.07\%, 1.66\%, and
1.71\% of opening equity, compared with 0.79\%
for the common-entry 0050 benchmark.

The results connect the fundamental preferences
used in Stage I with the economic outcomes of
Stage II.
Although portfolio weights and market prices
change over time, the income-oriented selection
preference remains observable in simulated
dividend contributions.

\subsection{Adaptive Policy Performance and
Benchmark Comparison}

Table~\ref{tab:v_primary_performance} compares
the four fully fixed policies, the fully
adaptive D\_D policy, and the entry-matched
0050 benchmark over 24 quarters.

\begin{table}[t]
\centering
\scriptsize
\caption{Performance of fully fixed and adaptive
QUBO policies over 24 quarters
(2019Q2--2025Q1).
Cum.: cumulative return; Vol.: annualized
volatility; MDD: maximum drawdown.
0050 returns use preference-matched entry dates.}
\label{tab:v_primary_performance}
\setlength{\tabcolsep}{3pt}
\begin{tabular}{llrrrr}
\toprule
Pref. & Policy & Cum. (\%) & Vol. (\%)
& MDD (\%) & Sharpe\\
\midrule
G1 & F1 & 307.77 & 36.49 & -52.04 & .86\\
G1 & F2 & 191.22 & 18.68 & -29.95 & 1.10\\
G1 & F3 & 78.12  & 18.43 & -36.69 & .65\\
G1 & F4 & 152.53 & 18.41 & -35.41 & .98\\
G1 & D\_D & \textbf{384.95}
   & 27.99 & -41.48 & 1.13\\
G1 & 0050 & 152.96 & -- & -- & --\\
\midrule
B1 & F1 & 79.94  & 32.66 & -54.83 & .48\\
B1 & F2 & 85.78  & 16.96 & -33.96 & .73\\
B1 & F3 & \textbf{167.29}
   & 17.76 & -31.63 & 1.07\\
B1 & F4 & 35.81  & 17.69 & -36.34 & .39\\
B1 & D\_D & 82.61 & 25.03 & -40.62 & .55\\
B1 & 0050 & 151.45 & -- & -- & --\\
\midrule
I1 & F1 & 209.20 & 34.05 & -58.78 & .76\\
I1 & F2 & 197.32 & 16.20 & -32.82 & 1.27\\
I1 & F3 & 105.64 & 16.39 & -33.68 & .86\\
I1 & F4 & 178.16 & 17.31 & -37.86 & 1.13\\
I1 & D\_D & \textbf{231.22}
   & 25.72 & -41.98 & .95\\
I1 & 0050 & 151.45 & -- & -- & --\\
\bottomrule
\end{tabular}
\end{table}

D\_D achieves the highest cumulative return
among the five primary policies for Growth
(384.95\%) and Income (231.22\%).
Compared with F1, D\_D improves cumulative
return, volatility, maximum drawdown, and
Sharpe ratio across all three preferences.

The fixed policies also show distinct
risk--return characteristics.
For Balanced, F3 achieves a cumulative return
of 167.29\%, compared with 82.61\% for D\_D.
F2 provides lower volatility and smaller
drawdowns than D\_D across all three preferences.

These differences are reflected in the
resulting portfolio allocations.
Mean stock exposure is 104.42\% under F1,
100\% under F2--F4, and 95.47\% under D\_D.
Exposure above 100\% reflects borrowing
allowed by the soft exposure penalty.

Stock-normalized concentration (HHI) decreases
from 0.2466 under F1 to 0.1467 under D\_D,
although F2--F4 retain lower concentration.

Against the entry-matched 0050 benchmark,
D\_D achieves higher cumulative returns for
Growth and Income, while Balanced remains
below its benchmark.
Overall, eight of the 15 preference-policy
combinations exceed their matched 0050
cumulative returns.

The common-entry 0050 also provides a
reference for return composition.
Its 151.45\% cumulative return consists
of 120.03 percentage points from capital-value
changes and 31.42 points from cash dividends.
The Income preference provides a higher mean
quarterly dividend contribution under D\_D.

A supplementary 22-quarter analysis excludes
2021Q2 and 2023Q3 after observing the results.
Under this diagnostic, F2 exceeds D\_D for
all three preferences, reversing the original
ranking for Growth and Income.

These findings show that the suitability of
a parameter package depends on both investor
preferences and market conditions.
Adaptive QUBO provides a structured approach
to adjusting allocation objectives rather than
relying on one fixed parameter setting.

\subsection{Energy-Parameter Control}

The factorial experiment examines how
$\beta$ and $\rho$ influence allocation
within the common QUBO model.

The original energy function and its upper-triangular
QUBO representation in Eqs.~\eqref{eq:portfolio_energy}
and \eqref{eq:qubo_matrix} are independently evaluated
for all 288 factorial records. The maximum absolute
energy difference is approximately $4.05\times10^{-10}$,
confirming numerical consistency of the two
representations in the tested solutions.

\textit{Risk-penalty control:}
With fixed $\rho$, changing from F\_F to D\_F
reduces mean estimated portfolio variance
from $2.2761\times10^{-4}$ to
$1.6114\times10^{-4}$, a decrease of 29.2\%.

With adaptive $\rho$, the corresponding
reduction from F\_D to D\_D is 31.4\%.
Stock-normalized HHI also decreases from
0.1596 to 0.1454 and from 0.1608 to 0.1467,
respectively.

These results are consistent with the
risk-related diagonal and pairwise coefficients
in Eqs.~(\ref{eq:qubo_diagonal}) and
(\ref{eq:qubo_pairwise}).
The observed effects concern the specified
$\beta$ policy, including both coefficient
magnitude and regime-dependent variation.

\begin{figure}[t]
    \centering
    \includegraphics[width=\columnwidth]
    {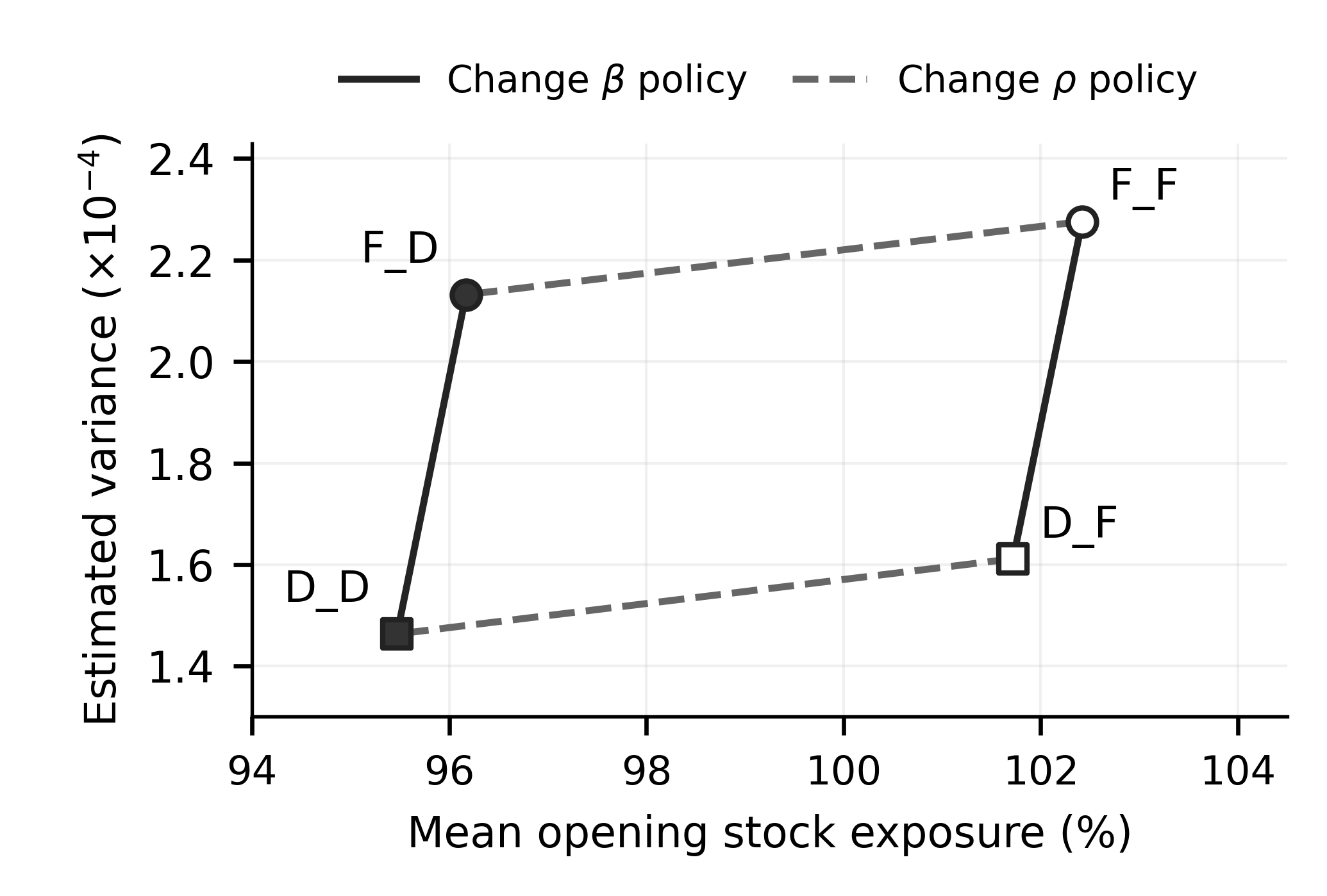}
    \caption{Mean stock exposure and estimated
    covariance variance across the four
    factorial policies.
    Solid and dashed lines indicate changes
    in the $\beta$ and $\rho$ policies,
    respectively.
    Each point summarizes 72 matched
    preference-quarter observations.}
    \label{fig:v_beta_rho_exposure}
\end{figure}

\textit{Exposure-target control:}
Adaptive $\rho$ controls a different aspect
of allocation.
Changing the target exposure from 100\%
to 85\% in HA/WC quarters reduces mean
stock exposure by 6.25 percentage points
under either $\beta$ policy.

All 30 defensive preference-quarter
allocations in each adaptive-$\rho$ policy
attain the 85\% target without post-SA
weight adjustment.

As illustrated in  Fig.~\ref{fig:v_beta_rho_exposure}, the $\beta$ policy primarily
controls estimated covariance risk, while the $\rho$
policy controls target stock exposure. The exposure
reduction of 6.25 percentage points is observed under
both $\beta$ policies, while the variance reduction
remains observable under both $\rho$ policies.

These complementary effects connect the mathematical
structure of the QUBO coefficients with observable
allocation decisions. They demonstrate that different
allocation objectives can be represented within a
common energy model without post-optimization
weight adjustment.

\textit{Risk--return trade-off:}
Compared with F\_F, D\_D reduces annualized
volatility from 31.65\% to 27.99\% for Growth,
28.29\% to 25.03\% for Balanced, and
29.67\% to 25.72\% for Income.

However, cumulative returns also decrease
under all three preferences.
For example, Growth decreases from 654.23\%
to 384.95\%, while Income decreases from
528.67\% to 231.22\%.

These outcomes show that stronger risk and exposure
control may reduce market participation and cumulative
return. The purpose of parameter adaptation is therefore
not to maximize historical return alone, but to provide
a structured mechanism for adjusting allocation objectives.

The results support the controllability of the common
QUBO energy model under the specified parameter
policies. They do not establish that a particular
adaptive policy is universally superior to all possible
fixed settings.

\subsection{Market-State Information and Adaptability}

Dual-Wave provides the market-state information
used to activate the parameter policies.
Among the 24 quarters, ten are classified
as defensive (HA/WC) and 14 as nondefensive
(SH/RW).

Among eight quarters with negative common-entry
0050 returns, only three receive defensive
assignments.
Downside recall, precision, and specificity
are 37.5\%, 30.0\%, and 56.25\%, respectively.
These are quarterly operational diagnostics,
distinct from the original weekly prediction
targets.

For example, 2020Q1 is classified as Strong-High,
although the subsequent 0050 return is $-19.05\%$.
The defensive exposure target is therefore
not activated.

Table~\ref{tab:conditional_policy} compares
D\_D with each fully fixed policy under different
market conditions.

\begin{table}[t]
\centering
\footnotesize
\caption{Mean quarterly return differences (percentage
points) between DD and fully fixed policies (PP),
averaged across matched preference-quarter observations.
Positive values favor DD. The 0050 Down subset overlaps
the regime subsets.}
\label{tab:conditional_policy}
\setlength{\tabcolsep}{4pt}
\begin{tabular}{lrrr}
\toprule
Fixed & HA/WC & SH/RW & 0050 Down\\
Policy & (10Q) & (14Q) & (8Q)\\
\midrule
F1 & +1.98 & -2.49 & +5.85\\
F2 & -1.68 & +4.39 & -0.80\\
F3 & -0.96 & +5.11 & +0.13\\
F4 & -0.59 & +4.83 & -0.04\\
\bottomrule
\end{tabular}
\end{table}

Under SH/RW, D\_D outperforms F2--F4
by 4.39--5.11 percentage points in mean
quarterly return, but these fixed policies
perform better under HA/WC.

During quarters with negative 0050 returns,
D\_D improves mean quarterly return by
5.85 percentage points relative to F1,
while F2 retains a small advantage.

These conditional results show that the effectiveness
of an adaptive policy depends on both market-state
information and the selected parameter mapping.
No single policy dominates across all investor
preferences and market conditions examined.

Market-state prediction and QUBO allocation
optimization are separate but connected components.
The market signal determines when a policy is
activated, while QUBO and SA determine how the
specified allocation objective is implemented.

Although the current market-state identification is
imperfect, the factorial results demonstrate that
the QUBO model can respond to different risk and
exposure objectives. Improvements in market-state
identification can therefore be investigated without
redesigning the underlying energy model.

The finite SA search also leaves room for improvement.
Among 30 new FD solves, ten have a known feasible
candidate with lower energy under the same objective,
although all attain the intended exposure target.

Together, these findings distinguish three opportunities
for improvement: market-state identification,
parameter-policy design, and optimization search.
The common QUBO energy model can be retained while
these components are improved.

\section{Conclusion}

This study develops a two-stage adaptive QUBO framework
that integrates preference-aware stock selection with
market-informed portfolio allocation. A common energy
model represents different allocation objectives through
predefined parameter policies.

The results show that investor preferences remain
observable in portfolio return composition. The fully
adaptive policy achieves the highest cumulative returns
among the five primary policies for Growth and Income,
while fixed policies retain advantages under other
risk--return conditions.

The factorial analysis demonstrates that the $\beta$
and $\rho$ policies provide complementary control over
estimated portfolio risk and stock exposure. The
defensive exposure targets are attained without
post-optimization weight adjustment.

The main contribution of this framework is its ability
to represent and adapt optimization objectives without
relying on a single fixed parameter setting. By separating
market-state prediction, parameter-policy design, and
allocation optimization, the framework allows each
component to be improved while retaining the underlying
QUBO model.

Although this study uses classical simulated annealing,
the binary quadratic formulation provides a basis for
future quantum and hybrid optimization studies. Future
work will examine improved market-state identification,
out-of-sample parameter evaluation, and solution quality
and computational efficiency across different
optimization platforms.


\bibliographystyle{IEEEtran}
\bibliography{references}

\end{document}